\pdfoutput=1
\PassOptionsToPackage{unicode}{hyperref}
\PassOptionsToPackage{hyphens}{url}
\PassOptionsToPackage{dvipsnames,svgnames,x11names}{xcolor}
\documentclass[
  12pt]{article}

\usepackage{amsmath,amssymb}
\usepackage{iftex}
\ifPDFTeX
  \usepackage[T1]{fontenc}
  \usepackage[utf8]{inputenc}
  \usepackage{textcomp} % provide euro and other symbols
\else % if luatex or xetex
  \usepackage{unicode-math}
  \defaultfontfeatures{Scale=MatchLowercase}
  \defaultfontfeatures[\rmfamily]{Ligatures=TeX,Scale=1}
\fi
\usepackage{lmodern}
\ifPDFTeX\else
\fi
\IfFileExists{upquote.sty}{\usepackage{upquote}}{}
\IfFileExists{microtype.sty}{% use microtype if available
  \usepackage[]{microtype}
  \UseMicrotypeSet[protrusion]{basicmath} % disable protrusion for tt fonts
}{}
\makeatletter
\@ifundefined{KOMAClassName}{% if non-KOMA class
  \IfFileExists{parskip.sty}{%
    \usepackage{parskip}
  }{% else
    \setlength{\parindent}{0pt}
    \setlength{\parskip}{6pt plus 2pt minus 1pt}}
}{% if KOMA class
  \KOMAoptions{parskip=half}}
\makeatother
\usepackage{xcolor}
\makeatletter
\ifx\paragraph\undefined\else
  \let\oldparagraph\paragraph
  \renewcommand{\paragraph}{
    \@ifstar
      \xxxParagraphStar
      \xxxParagraphNoStar
  }
  \newcommand{\xxxParagraphStar}[1]{\oldparagraph*{#1}\mbox{}}
  \newcommand{\xxxParagraphNoStar}[1]{\oldparagraph{#1}\mbox{}}
\fi
\ifx\subparagraph\undefined\else
  \let\oldsubparagraph\subparagraph
  \renewcommand{\subparagraph}{
    \@ifstar
      \xxxSubParagraphStar
      \xxxSubParagraphNoStar
  }
  \newcommand{\xxxSubParagraphStar}[1]{\oldsubparagraph*{#1}\mbox{}}
  \newcommand{\xxxSubParagraphNoStar}[1]{\oldsubparagraph{#1}\mbox{}}
\fi
\makeatother

\usepackage{longtable,booktabs,array}
\usepackage{calc} % for calculating minipage widths
\usepackage{etoolbox}
\makeatletter
\patchcmd\longtable{\par}{\if@noskipsec\mbox{}\fi\par}{}{}
\makeatother
\IfFileExists{footnotehyper.sty}{\usepackage{footnotehyper}}{\usepackage{footnote}}
\makesavenoteenv{longtable}
\usepackage{graphicx}
\makeatletter
\def\maxwidth{\ifdim\Gin@nat@width>\linewidth\linewidth\else\Gin@nat@width\fi}
\def\maxheight{\ifdim\Gin@nat@height>\textheight\textheight\else\Gin@nat@height\fi}
\makeatother
\setkeys{Gin}{width=\maxwidth,height=\maxheight,keepaspectratio}
\makeatletter
\def\fps@figure{htbp}
\makeatother

\makeatletter
\@ifpackageloaded{caption}{}{\usepackage{caption}}
\AtBeginDocument{%
\ifdefined\contentsname
  \renewcommand*\contentsname{Table of contents}
\else
  \newcommand\contentsname{Table of contents}
\fi
\ifdefined\listfigurename
  \renewcommand*\listfigurename{List of Figures}
\else
  \newcommand\listfigurename{List of Figures}
\fi
\ifdefined\listtablename
  \renewcommand*\listtablename{List of Tables}
\else
  \newcommand\listtablename{List of Tables}
\fi
\ifdefined\figurename
  \renewcommand*\figurename{Figure}
\else
  \newcommand\figurename{Figure}
\fi
\ifdefined\tablename
  \renewcommand*\tablename{Table}
\else
  \newcommand\tablename{Table}
\fi
}
\@ifpackageloaded{float}{}{\usepackage{float}}
\floatstyle{ruled}
\@ifundefined{c@chapter}{\newfloat{codelisting}{h}{lop}}{\newfloat{codelisting}{h}{lop}[chapter]}
\floatname{codelisting}{Listing}

\makeatother
\makeatletter
\@ifpackageloaded{caption}{}{\usepackage{caption}}
\@ifpackageloaded{subcaption}{}{\usepackage{subcaption}}
\makeatother

\ifLuaTeX
  \usepackage{selnolig}  % disable illegal ligatures
\fi
\usepackage[]{natbib}

\usepackage{bookmark}

\IfFileExists{xurl.sty}{\usepackage{xurl}}{} % add URL line breaks if available
\hypersetup{
  pdftitle={Stein’s Phenomenon on the Simplex: Shrinkage Estimation of the Compositional Mean},
  colorlinks=true,
  linkcolor={blue},
  filecolor={Maroon},
  citecolor={Blue},
  urlcolor={Blue},
  pdfcreator={LaTeX via pandoc}}

\usepackage{mathtools,amsthm,amsfonts,latexsym}
\usepackage{epsfig}
\usepackage{enumerate}
\usepackage{multirow}

\theoremstyle{plain}
\newtheorem{theorem}{\sc Theorem}

\theoremstyle{remark}

\theoremstyle{definition}

\newtheorem{assumption}{\sc Assumption}

\def\argmin{\mathop{\rm argmin}}

\def\Cov{\mbox{Cov}}

\def\var{\mbox{Var}}

\def\E{\mbox{E}}
\def\tr{\mbox{tr}}

\def\clr{\mbox{clr}}
\def\ilr{\mbox{ilr}}
\def\iilr{\mbox{ilr}^{-1}}

\def\R{\mathbb{R}}
\def\Deltap{\Delta^{p-1}}

\def\mv{\mathbf m}   
   
   \def\xv{\mathbf x}
\def\yv{\mathbf y} \def\zv{\mathbf z}

\def\Iv{\mathbf I}

\def\Uv{\mathbf U} \def\Vv{\mathbf V}  \def\Xv{\mathbf X}

\newcommand{\muv}{\boldsymbol{\mu}}
\newcommand{\nuv}{\mbox{\boldmath{$\nu$}}}

\newcommand{\Psiv}{\mbox{\boldmath{$\Psi$}}}

\newcommand{\Sigmav}{\mbox{\boldmath{$\Sigma$}}}

\newcommand{\thetav}{\mbox{\boldmath{$\theta$}}}

  \newcommand{\Cc}{\mathcal{C}}

\renewcommand{\Pr}{\operatorname{Pr}}

\def\hmus{\hat\muv} \def\hmujs{\hat\muv_{JS}}
\def\propestm{\hmus_S^*}

\newcommand{\bi}{\begin{itemize}} \newcommand{\ei}{\end{itemize}}
\newcommand{\be}{\begin{enumerate}} \newcommand{\ee}{\end{enumerate}}
\newcommand{\bb}{\begin{block}} \newcommand{\eb}{\end{block}}
\newcommand{\ba}{\begin{align}} \newcommand{\ea}{\end{align}}
\newcommand{\bd}{\begin{align*}} \newcommand{\ed}{\end{align*}}
\begin{document}
\def\spacingset#1{\renewcommand{\baselinestretch}%
{#1}\small\normalsize} \spacingset{1}

\title{\bf Stein’s Phenomenon on the Simplex:
Shrinkage Estimation of the Compositional Mean%
\thanks{This is the original submitted manuscript.
A revised version has been accepted for publication in
\href{https://www.tandfonline.com/journals/utas20}
{\textit{The American Statistician}},
published by Taylor \& Francis.}}

\author{Yian Kim\hspace{.2cm}\\
    Graduate School of Data Science, KAIST\\
    and \\
    Jeongyoun Ahn\thanks{\textit{jyahn@kaist.ac.kr}} \\
    Department of Industrial and Systems Engineering, KAIST}

\date{}
\maketitle

\bigskip
\begin{abstract}
 Estimating the mean of compositional data is a foundational problem in microbiome, geochemical, and economic studies, yet the standard estimator---the closed geometric mean---becomes unstable in the high-dimension, low-sample-size (HDLSS) regimes that increasingly define modern applications. We show that a James-Stein phenomenon holds on the simplex: the closed geometric mean is inadmissible, and a simple shrinkage toward the barycenter strictly improves upon it. Working in the Aitchison geometry, we derive a class of shrinkage estimators as the solution to a penalized Kullback-Leibler objective and obtain a closed-form expression for the oracle shrinkage factor. We establish that the proposed plug-in estimator is minimax and uniformly dominates the closed geometric mean under log-ratio squared-error loss whenever the composition has at least five components ($p\ge 5$). Furthermore, we characterize the exact distribution of the oracle shrinkage factor and prove that the probability of beneficial shrinkage tends to one as $p$ grows, providing a rigorous justification for regularization in high-dimensional compositional settings. Simulations and applications to microbiome and household-expenditure data confirm consistent risk reduction across mean structures and covariance regimes, suggesting that shrinkage toward the barycenter should be a default tool for compositional mean estimation.
\end{abstract}

\noindent%

\vfill

\newpage
\spacingset{1.8} % DON'T change the spacing!

\section{Introduction}

Compositional data---vectors of proportions constrained to sum to one---arise in microbiome studies, geochemistry, ecology, and economics, wherever observations describe parts of a whole rather than independent quantities \citep{gloor2017microbiome, buccianti2011geochemistry, fry2011economics}. Because such data live on the unit simplex rather than in Euclidean space, the unit-sum constraint forces negative correlations among components and renders the standard arithmetic mean geometrically inappropriate. \citet{aitchison1986statistical} resolved this by equipping the simplex with a Euclidean vector-space structure based on log-ratios, under which the \emph{closed geometric mean} emerges as the natural analog of the sample mean: it is the maximum likelihood estimator under the logistic-normal model, the best linear unbiased estimator, the sample Fr\'echet mean under the Aitchison distance, and the minimizer of the aggregate Kullback--Leibler divergence \citep{pawlowsky2015modeling}.

Despite these favorable properties, the closed geometric mean inherits the central weakness of any sample-mean-type estimator: it becomes statistically inefficient in high dimensions. In modern compositional applications, this limitation is acute. Microbiome studies routinely report hundreds of taxa from tens of samples; geochemical and economic surveys exhibit similar imbalances. The difficulty is compounded by the geometry of the simplex itself: under the Aitchison framework, errors are measured on the log-ratio scale, so components with small true values contribute disproportionately to estimation error. In high-dimension, low-sample-size (HDLSS) regimes, sampling noise across many such components accumulates, and the geometric mean is pulled toward the boundary of the simplex, where the log-ratio scale magnifies every remaining error.

For unconstrained data in Euclidean space, this difficulty is classical and has a celebrated resolution: the James--Stein phenomenon \citep{stein1956inadmissibility, james1961estimation}. When the dimension is three or greater, the sample mean is inadmissible under squared loss, and uniformly better estimators can be obtained by shrinking toward a fixed target. This insight has since been extended to a remarkable range of structured spaces---Hadamard manifolds \citep{mccormack2022stein}, symmetric positive-definite matrices \citep{yang2019shrinkage}, and portfolio weight vectors constrained to sum to one \citep{bodnar2018estimation}---confirming that Stein's phenomenon is a property of dimension rather than of Euclidean structure per se. In the compositional setting, however, shrinkage has been explored almost exclusively through Bayesian priors \citep{iyengar1998box, huston2012hierarchical, napier2015composite, erb2023power}; a frequentist, decision-theoretic account of Stein-type estimation on the simplex has yet to be developed. This raises a natural question: does a James-Stein phenomenon hold for compositional means, and if so, when is shrinkage beneficial and by how much?

This paper answers these questions affirmatively. Let $\Xv = (X_1, \ldots, X_p)$ denote a compositional random vector taking values in the open unit simplex
\[
\Delta^{p-1} = \Big\{(x_1, \ldots, x_p) \in \mathbb{R}^p \mid x_j > 0, \; \forall j, \;
\sum_{j=1}^p x_j = 1\Big\},
\]
and let $\muv = \mathbb{E}(\Xv) \in \Delta^{p-1}$ denote the population mean. We show that the closed geometric mean is inadmissible on the simplex of dimension five or higher, and that a simple, closed-form shrinkage estimator strictly dominates it. Shrinkage is implemented via the \emph{powering} operation---the simplex analog of scalar multiplication---and the target is the barycenter $\nuv:= p^{-1}(1, \ldots, 1)$, which is in line with shrinkage targets proposed in \citet{hausser2009entropy} and \citet{erb2023power}. The estimator itself emerges as the unique minimizer of a penalized Kullback--Leibler objective in which the loss and the penalty share the same information-geometric form, ensuring that the resulting procedure is geometrically coherent.

Our contributions are fivefold. We derive a one-parameter family of shrinkage estimators of the compositional mean via a penalized KL objective, recovering the classical James--Stein estimator as a special case and admitting a Bayesian interpretation as a MAP estimator under a logistic-normal prior. For the oracle shrinkage factor, we obtain a closed-form expression and derive its exact distribution and first two moments. Substituting a plug-in factor based on sample quantities, we prove that the resulting estimator is minimax and uniformly dominates the closed geometric mean under log-ratio squared-error loss whenever the composition has at least five components. We further show that the probability of beneficial shrinkage exceeds one-half whenever $p \geq 3$ and converges to one as $p$ grows, so that in high-dimensional compositional settings, shrinking is asymptotically the right thing to do. Finally, simulations across diverse mean and covariance structures, together with applications to microbiome and household-expenditure data, confirm consistent risk reduction, with the plug-in estimator tracking the oracle closely throughout. We view these results as a complement to the existing toolkit for compositional data analysis, and a starting point for analogous shrinkage developments in compositional covariance and regression estimation.

A brief note on zero values. Because the population mean $\muv$ represents an average composition over the sampling distribution, it is natural to assume that all of its components are strictly positive, even when individual observations contain zero entries arising from detection thresholds, rounding, or limited sequencing depth. Estimation on the simplex nonetheless requires that the observations be strictly positive to define log-ratio transformations, and we apply standard zero-replacement preprocessing. The Supplementary Material shows that our empirical conclusions are essentially invariant to the choice of replacement strategy.

The remainder of the paper is organized as follows. Section~2 reviews the Aitchison geometry and derives the proposed estimator. Section~3 analyzes the oracle shrinkage factor, derives a tractable plug-in approximation, and establishes minimaxity and dominance. Section~4 presents simulations and three real-data applications. Section~5 concludes. Proofs, extensions to general covariance structures, and robustness analyses for zero-replacement appear in the Supplementary Material.

\section{A shrinkage estimator for the compositional mean}

\subsection{Aitchison geometry and log-ratio transformations}

Because compositional data are scale-invariant, applying standard Euclidean operations to them is geometrically inappropriate and yields misleading results. The \emph{Aitchison geometry} \citep{aitchison1986statistical, egozcue2003isometric} resolves this by endowing the simplex with a Euclidean vector-space structure that respects the unit-sum constraint. We briefly review the operations and transformations used throughout the paper.

The \emph{closure} operator $\Cc[\cdot]$ projects any positive vector $\yv = (y_1, \ldots, y_p) \in \R^p_+$ onto the simplex $\Deltap$ by normalizing its components to sum to one:
\[
\Cc[\yv] = \left(\frac{y_1}{\sum_{j=1}^p y_j}, \ldots, \frac{y_p}{\sum_{j=1}^p y_j}\right).
\]
Using closure, the Aitchison geometry defines two primary operations on the simplex. The \emph{perturbation} of two compositions $\xv, \yv \in \Delta^{p-1}$, analogous to vector addition, is the closed component-wise product, $\xv \oplus \yv = \Cc[(x_1 y_1, \ldots, x_p y_p)]$. \emph{Powering} by a scalar $c \in \R$, analogous to scalar multiplication, is the closed component-wise exponentiation, $c \odot \xv = \Cc[(x_1^c, \ldots, x_p^c)]$. The simplex is further equipped with the \emph{Aitchison inner product},
\[
\langle \xv, \yv \rangle_a = \frac{1}{2p} \sum_{i=1}^p \sum_{j=1}^p \log\!\left(\frac{x_i}{x_j}\right) \log\!\left(\frac{y_i}{y_j}\right),
\]
under which $(\Delta^{p-1}, \oplus, \odot, \langle \cdot, \cdot \rangle_a)$ becomes a Euclidean vector space.

This geometry is most conveniently accessed through log-ratio transformations, which provide isometries between the simplex and ordinary Euclidean space. The centered log-ratio (clr) transform maps a composition $\xv$ to $\R^p$ via
\[
\clr(\xv) = \left(\log\frac{x_1}{g(\xv)}, \ldots, \log\frac{x_p}{g(\xv)}\right),
\]
where $g(\xv) = \left(\prod_{j=1}^p x_j\right)^{1/p}$ is the geometric mean of the components. Under this map, operations on the simplex correspond directly to Euclidean operations on the clr coordinates; in particular, $\langle \xv, \yv \rangle_a = \langle \clr(\xv), \clr(\yv) \rangle$, where $\langle \cdot, \cdot \rangle$ denotes the standard Euclidean inner product.

The clr transform satisfies $\clr(\xv)^\top \mathbf{1} = 0$, so its image is a $(p-1)$-dimensional subspace of $\R^p$ and the covariance matrix of $\clr(\Xv)$ is singular. To work in a non-degenerate Euclidean space, we use the isometric log-ratio (ilr) transformation
\[
\ilr(\xv) = \clr(\xv)\Psiv^\top,
\]
where the rows of $\Psiv \in \R^{(p-1)\times p}$ form an orthonormal basis of the subspace orthogonal to $\mathbf{1}$. The ilr transformation is an isometry between the simplex (equipped with the Aitchison metric) and $\R^{p-1}$, so any alternative choice of basis $\Psiv$ leaves all statistical conclusions unchanged.

\subsection{Shrinkage via penalized KL divergence}

We work throughout with i.i.d.\ compositional samples drawn from a logistic-normal distribution. Let $\xv_1, \ldots, \xv_n \in \Deltap$ satisfy $\xv_i = \iilr(\zv_i) \oplus \muv$ with $\zv_i \sim N_{p-1}(\mathbf{0}, \Sigmav)$; we write $\xv_i \sim LN_p(\muv, \Sigmav)$. The logistic-normal distribution is a natural and broadly applicable model for compositional data. Through the ilr transformation, it inherits the full expressive power of the multivariate normal: any covariance structure on the ilr coordinates---spherical, autoregressive, compound-symmetric, factor-based, sparse---induces a valid covariance structure for $\xv$ on the simplex, so the model can capture essentially arbitrary patterns of dependence among components, subject only to the unit-sum constraint. By contrast, the Dirichlet distribution, while popular for its conjugacy, has a highly constrained covariance structure that is tightly tied to the mean parameters and cannot represent arbitrary dependence among components \citep{aitchison1986statistical}. The simplex-truncated multivariate normal \citep{adams2022integral} offers more flexibility but lacks the closed-form log-ratio structure that makes inference tractable. Likely for these reasons, the logistic-normal has become the default distributional model in modern compositional analysis, underlying work on Bayesian shrinkage \citep{iyengar1998box, erb2023power}, regression \citep{chen2017multiple}, and graphical models \citep{fang2023gmcoda}.

The standard estimator for the compositional mean $\muv$ is the \emph{closed geometric mean},
\[
\hat\muv_0 = \frac{1}{n} \odot (\xv_1 \oplus \cdots \oplus \xv_n),
\]
which serves as the simplex analog of the sample mean. It satisfies the natural perturbation equivariance property
\[
\hat\muv_0(\xv_1 \oplus \yv, \ldots, \xv_n \oplus \yv) = \hat\muv_0(\xv_1, \ldots, \xv_n) \oplus \yv
\quad \text{for any } \yv \in \Deltap,
\]
mirroring the translation equivariance of the arithmetic mean in Euclidean space. The closed geometric mean also enjoys several optimality characterizations: it is the minimizer of the aggregate Kullback--Leibler (KL) divergence from the sample,
\[
\hat\muv_0 = \argmin_{\muv \in \Deltap} \sum_{i=1}^n \mathrm{KL}(\muv \| \xv_i),
\qquad
\mathrm{KL}(\muv \| \xv) = \sum_{j=1}^p \mu_j \log\frac{\mu_j}{x_j},
\]
and, under the logistic-normal model, it coincides with the maximum likelihood estimator, the best linear unbiased estimator \citep{pawlowsky2015modeling}, and the sample Fr\'echet mean with respect to the Aitchison distance.

The optimality properties of $\hat\muv_0$ in low dimensions do not extend to high-dimensional regimes. As with its Euclidean counterpart, the closed geometric mean accumulates noise across components. In HDLSS settings, $\hat\muv_0$ drifts toward the boundary of the simplex with high variance, and small deviations are magnified into severe distortions of the estimated composition. This suggests that a Stein-type phenomenon ought to hold on the simplex --- that $\hat\muv_0$ can be uniformly improved by an estimator that biases compositions toward a fixed interior target.

A natural way to construct such an estimator is to modify the KL minimization problem that defines $\hat\muv_0$ by adding a penalty that pulls the solution toward the barycenter:
\begin{align}
\min_{\muv \in \Deltap} \sum_{i=1}^n \mathrm{KL}(\muv \| \xv_i) + \tau\, J(\muv),
\end{align}
where $\tau \geq 0$ controls the strength of regularization and $J(\muv)$ penalizes departures of $\muv$ from the barycenter $\nuv$. For geometric consistency with the loss, we take the penalty to be the KL divergence from the barycenter, $J(\muv) = \mathrm{KL}(\muv \| \nuv)$. The following theorem characterizes the minimizer in closed form and reveals that it takes the form of a powering of $\hat\muv_0$ toward the barycenter.

\begin{theorem}
For any $\tau \ge 0$, the optimization problem in (1) admits a unique minimizer
\begin{align}
\hmus_S: =\frac{n}{n+\tau} \odot \hat\muv_0.
\end{align}
\end{theorem}
The minimizer takes a simple and interpretable form: a powering of the closed geometric mean by the scalar $\alpha_n = n / (n+\tau) \in (0, 1]$, which we refer to as the \emph{shrinkage factor}. Because powering by a value in $(0, 1)$ pulls a composition toward the barycenter, $\alpha_n$ governs how strongly $\hat\muv_0$ is contracted toward the barycenter. The factor depends only on the ratio between the sample size and the penalty: when $n$ is small relative to $\tau$, $\alpha_n$ is close to zero and the shrinkage is strong, while as $n \to \infty$ with $\tau$ fixed, $\alpha_n \to 1$ and $\hmus_S$ converges to $\hat\muv_0$.

The form of $\hmus_S$ is not specific to the KL formulation. Replacing both terms in (1) with the squared Aitchison distance $d^2(\xv, \yv) = \|\clr(\xv) - \clr(\yv)\|_2^2$,
\[
\min_{\muv \in \Deltap} \sum_{i=1}^n d^2(\xv_i, \muv) + \tau\, d^2(\muv, \nuv),
\]
yields the same solution (2). The estimator can thus be viewed as minimizing a squared log-ratio estimation error subject to an $L_2$-type penalty on the magnitude of $\muv$ relative to the barycenter, which is precisely the simplex counterpart of the optimization underlying the classical James--Stein estimator. The connection is in fact exact: applying the standard James--Stein shrinkage to the ilr-transformed data and mapping the result back to the simplex gives
\[
\hmujs = \left(1 - \frac{(p-3)\sigma^2}{n\, \|\ilr(\hat\muv_0)\|^2}\right) \odot \hat\muv_0,
\]
which is the special case of (2) with the data-dependent choice
\[
\tau_{JS} = \frac{n(p-3)\sigma^2}{n\, \|\ilr(\hat\muv_0)\|^2 - (p-3)\sigma^2}.
\]
The estimator also has a Bayesian reading: (2) coincides with the maximum a posteriori (MAP) estimate under a logistic-normal model in which $\ilr(\muv)$ is assigned a centered normal prior with covariance $\tau^{-1}\Sigmav$.

\section{Analysis of the oracle shrinkage}

The shrinkage estimator $\hmus_S$ derived in Section~2.2 is parametrized by a single regularization parameter $\tau$, and its statistical performance depends critically on the choice of this parameter. In this section, we study its ideal choice, derive a tractable plug-in approximation, and establish decision-theoretic guarantees for the resulting estimator.

We begin with the \emph{oracle shrinkage} $T$, the value of $\tau$ that minimizes the squared estimation error in the ilr-transformed space:
\begin{align}
T := \argmin_{\tau \in \R} \|\ilr(\hmus_S) - \ilr(\muv)\|^2.
\end{align}
Although $T$ depends on the unknown mean $\muv$ and is therefore not directly computable, it serves as the benchmark against which any practical choice of $\tau$ must be measured. A first natural question is whether shrinkage is beneficial at all: since $\tau = 0$ returns the unregularized geometric mean, shrinkage helps for a given dataset precisely when $T > 0$. The following theorem expresses $T$ in closed form, which will allow us to characterize its distribution and, in turn, the regimes in which shrinkage is needed.

\begin{theorem}
The oracle shrinkage $T$ defined in (3) is given by:
\begin{align}
T = n\left(\frac{\| \ilr(\hat\muv_0) \|^2}{\langle \ilr(\hat\muv_0), \ilr(\muv)\rangle } - 1 \right).
\end{align}
\end{theorem}

Equation (4) has a clear geometric reading: shrinkage is beneficial ($T > 0$) precisely when, in ilr coordinates, the squared length of $\hat\muv_0$ exceeds its inner product with the true mean $\muv$. Geometrically, this is the regime in which the sample geometric mean has been inflated by noise relative to the signal it is trying to estimate---a typical manifestation of high-dimensional noise accumulation. Since $\muv$ is unknown in practice, the relevant question is how often this regime occurs probabilistically, which motivates a study of the distribution of $T$.

We carry out the distributional analysis of $T$ in the canonical setting where the ilr coordinates have a scalar covariance, $\Sigmav = \sigma^2 \Iv_{p-1}$; the extension to general $\Sigmav$ is treated in Section~S1 of the Supplementary Material. A scalar ilr covariance does \emph{not} imply independence of the raw compositional components: the unit-sum constraint forces them to be negatively correlated, and $\sigma^2$ governs the overall magnitude of this dependence.

Under this model, the distribution of $T$ admits a closed-form expression in terms of the standard normal and non-central chi-squared distributions.

\begin{figure}[!t]
    \centering
    \includegraphics[width=0.60\linewidth]{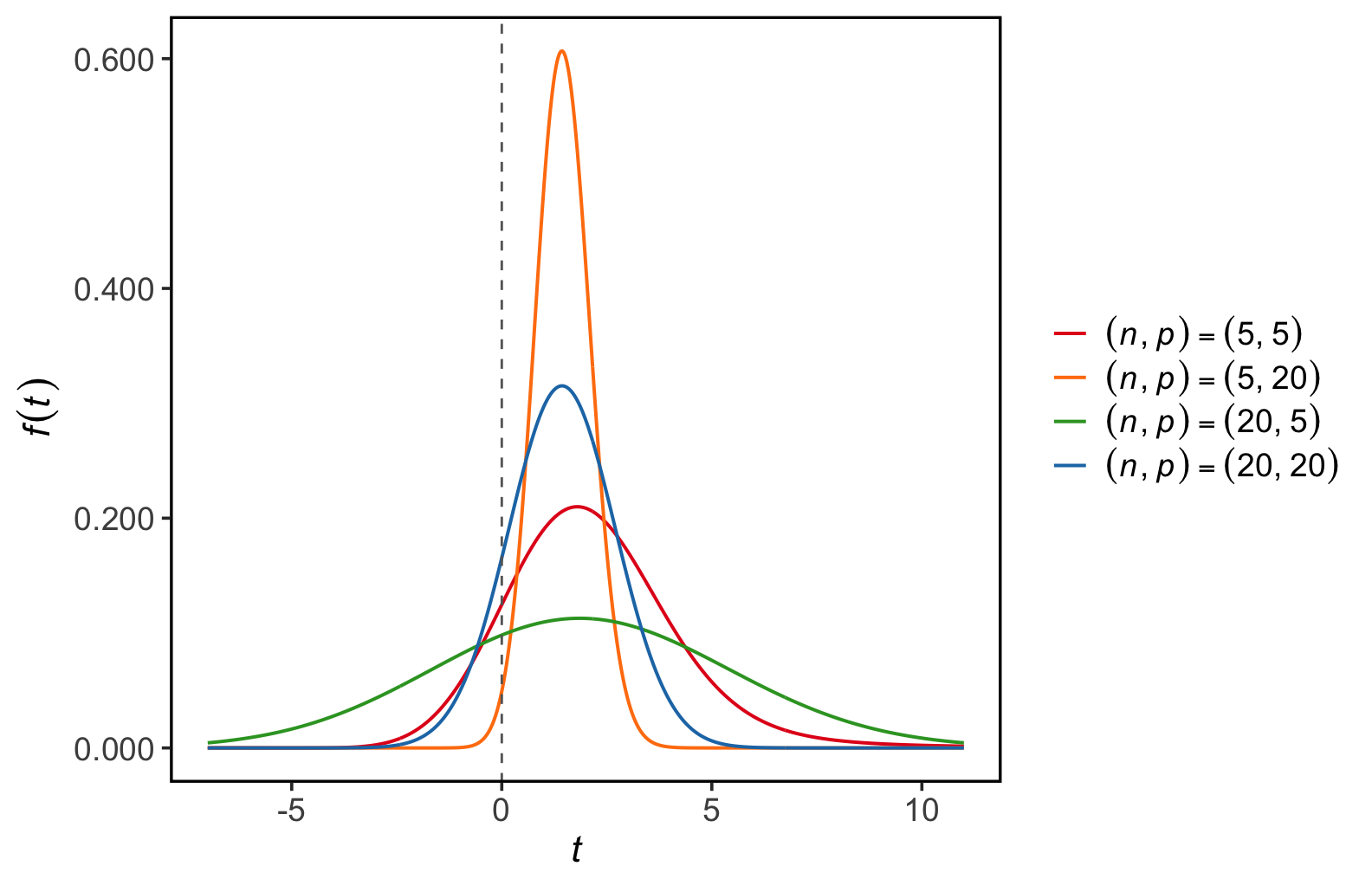}
    \caption{Density of the oracle shrinkage $T$ under $LN_p(\muv, \Iv_{p-1})$ with $\muv = \Cc[(1, 2, \ldots, p)]$, for four combinations of sample size $n$ and dimension $p$. The probability mass concentrates on $T > 0$ as $p$ grows or $n$ shrinks, indicating that shrinkage is most beneficial in HDLSS regimes.}

\end{figure}

\begin{theorem}
Let $\xv_1, \ldots, \xv_n \stackrel{\mathrm{iid}}{\sim} LN_p(\muv, \sigma^2 \Iv_{p-1})$, and let $\Phi(\cdot)$ and $G_{m, \lambda}(\cdot)$ denote the CDFs of the standard normal distribution and the non-central chi-squared distribution with $m$ degrees of freedom and non-centrality parameter $\lambda$, respectively. The CDF of the oracle shrinkage $T$ defined in (4) is
\begin{align}
F(t; \muv, \sigma^2) = G_{p-1, \lambda(t)}\!\left(\frac{(n+t)^2 \|\ilr(\muv)\|^2}{4 \sigma^2 n}\right) \operatorname{sgn}(n+t) + \Phi\!\left(-\frac{\sqrt{n}\,\|\ilr(\muv)\|}{\sigma}\right),
\end{align}
where $\lambda(t) = (n-t)^2 \|\ilr(\muv)\|^2 / (4\sigma^2 n)$.
\end{theorem}

Differentiating (5) yields a closed form for the density of $T$:
\begin{align}
f(t; \muv, \sigma^2) = \frac{\|\ilr(\muv)\|^2}{2\sigma^2 n} \bigg\{
&(n-t)\, g_{p+1, \lambda(t)}\!\left(\frac{(n+t)^2 \|\ilr(\muv)\|^2}{4\sigma^2 n}\right) \\ \nonumber
&+ (n+t)\, g_{p-1, \lambda(t)}\!\left(\frac{(n+t)^2 \|\ilr(\muv)\|^2}{4\sigma^2 n}\right)
\bigg\} \operatorname{sgn}(n+t),
\end{align}
where $g_{m, \lambda}(\cdot)$ is the density of the non-central chi-squared distribution with $m$ degrees of freedom and non-centrality $\lambda$, and $\lambda(t)$ is as in Theorem~3. Figure~1 plots this density for several combinations of $n$ and $p$ under $\muv = \Cc[(1, 2, \ldots, p)]$ and $\sigma^2 = 1$. The probability mass concentrates on the positive half-line as $p$ grows or $n$ shrinks, confirming that shrinkage is most beneficial in HDLSS regimes.

The following theorem formalizes the trend in Figure~1: whenever $p \geq 3$, the oracle shrinkage is positive, and hence strictly improves on the geometric mean, with probability exceeding one-half for every $\muv\in \Deltap$ and every $n$.

\begin{theorem}
Suppose $p \geq 3$. Then for any $\muv \in \Deltap$ and any sample size $n$,
\[
\Pr(T > 0) > \tfrac{1}{2}.
\]
\end{theorem}

To construct a plug-in estimator of $T$, we examine its first two moments in the high-dimensional limit $p \to \infty$ with $n$ fixed, under a mild condition on the asymptotic magnitude of $\muv$.

\begin{assumption}
There exists a constant $c > 0$ such that $\|\ilr(\muv)\|^2 / p \to c$ as $p \to \infty$.
\end{assumption}

The assumption states that the squared ilr-norm of $\muv$ grows linearly with $p$, or equivalently, that the average ilr-coordinate of $\muv$ remains bounded away from zero as new components are added. This is a natural scaling for compositional models in which each component contributes a comparable amount of information about $\muv$.

\begin{theorem}
Under the conditions of Theorem~3 and Assumption~1, the first two moments of the oracle shrinkage $T$ satisfy
\begin{align*}
\E[T] &= \frac{(p-1)\sigma^2}{\|\ilr(\muv)\|^2} + O(p^{-1}), \\
\var[T] &= \frac{n\sigma^2}{\|\ilr(\muv)\|^2} + \frac{(p-1)^2 \sigma^6}{n\|\ilr(\muv)\|^6} + O(p^{-2}) \;=\; O(p^{-1}).
\end{align*}
\end{theorem}

The leading term of $\E[T]$, $(p-1)\sigma^2 / \|\ilr(\muv)\|^2$, reveals the three drivers of optimal shrinkage: stronger shrinkage is required when the noise level $\sigma^2$ is high, when the dimension $p$ is large, or when the true mean $\muv$ lies close to the barycenter $\nuv$ and the signal $\|\ilr(\muv)\|^2$ is correspondingly weak. The variance, in turn, decays at rate $O(p^{-1})$, so $T$ concentrates tightly around its mean in high dimensions.

Combining Theorem~5 with a Chebyshev-type bound sharpens Theorem~4: not only is shrinkage beneficial more often than not in any $p \geq 3$, but in the high-dimensional limit it is beneficial almost surely.

\begin{theorem}
Under the conditions of Theorem~3 and Assumption~1, the probability that $T > 0$ satisfies
\[
\Pr(T > 0) \;\geq\; 1 - \frac{1}{p}\left(\frac{cn}{\sigma^2} + \frac{\sigma^2}{cn}\right) + O(p^{-2}) \;=\; 1 - O(p^{-1})
\]
as $p \to \infty$.
\end{theorem}
Together, Theorems~4 and 6 establish that shrinkage is not just a worst-case improvement but the asymptotically inevitable choice in high-dimensional compositional models. We now turn to the plug-in construction.

The leading term of $\E[T]$ in Theorem~5, $(p-1)\sigma^2 / \|\ilr(\muv)\|^2$, depends on the unknown $\muv$ and $\sigma^2$ but is otherwise explicit. Replacing each unknown by its sample counterpart---$\|\ilr(\muv)\|^2$ by $\|\ilr(\hat\muv_0)\|^2$ and $\sigma^2$ by the logistic-normal MLE $\hat\sigma^2$---yields the plug-in shrinkage parameter
\begin{align}
\hat\tau^* := \frac{(p-1)\hat\sigma^2}{\|\ilr(\hat\muv_0)\|^2}.
\end{align}
The resulting \emph{plug-in shrinkage estimator} is
\begin{align}
\hmus_S^* := \frac{n}{n + \hat\tau^*} \odot \hat\muv_0.
\end{align}
Theorems~4 and 6 ensure that shrinkage is the right action with high probability; Theorem~5 ensures that $\hat\tau^*$ is a good approximation of the oracle. What remains is to verify that the plug-in estimator $\hmus_S^*$ inherits the desired risk properties.

We measure estimation accuracy by the log-ratio squared error (LRSE) risk
\[
R(\muv, \hat\muv) = \E\big[\|\ilr(\hat\muv) - \ilr(\muv)\|^2\big],
\]
the natural Aitchison-geometric analog of mean squared error. Under this risk, the closed geometric mean has constant risk $R(\muv, \hat\muv_0) = (p-1)\sigma^2 / n$, independent of $\muv$. The following theorem, which follows by applying the classical \citet{baranchik1970family} and \citet{efron1976families} results to the ilr-transformed estimator, establishes that $\hmus_S^*$ uniformly improves on this constant risk and is itself minimax.

\begin{theorem}
For any $p \geq 5$, the plug-in shrinkage estimator $\hmus_S^*$ is minimax and dominates the closed geometric mean under LRSE risk:
\[
R(\muv, \hmus_S^*) \leq R(\muv, \hat\muv_0) \quad \text{for all } \muv \in \Deltap,
\qquad
\sup_{\muv} R(\muv, \hmus_S^*) = \inf_{\delta} \sup_{\muv} R(\muv, \delta).
\]
\end{theorem}

The threshold $p \geq 5$ comes from the conditions of \citet{baranchik1970family}: the shrinkage factor used by $\hmus_S^*$ corresponds to a Baranchik-type estimator in $\R^{p-1}$, which is minimax provided $p - 1 \geq 4$. Since this requirement does not depend on $n$, the dominance result applies for all sample sizes, including the small-$n$ HDLSS regime that motivates the paper.

\section{Empirical Evaluation}

\subsection{Simulation}

We assess the proposed estimator on simulated data across a range of dimensions and sample sizes. Two complementary scenarios are considered. Simulation~I varies the structure of the mean vector $\muv$ under a fixed covariance, while Simulation~II varies the covariance $\Sigmav$ under a fixed $\muv$. Performance is reported in terms of LRSE and KL divergence between the true and estimated compositional means.

We compare four estimators throughout. The proposed plug-in estimator $\propestm$ uses $\hat\tau^* = (p-1)\hat\sigma^2 / \|\ilr(\hat\muv_0)\|^2$, as defined in (7). The oracle estimator $\hat\muv_{\mathrm{oracle}}$ uses the deterministic shrinkage $\tau^* = (p-1)\sigma^2 / \|\ilr(\muv)\|^2$, which substitutes the population quantities for their sample counterparts in $\hat\tau^*$ and serves as the best achievable performance under the asymptotic approximation. The closed geometric mean $\hat\muv_0$ is the standard benchmark. As a fourth comparison we include the arithmetic sample mean $\bar{\xv} = n^{-1}\sum_{i=1}^n \xv_i$, which is widely used as a descriptive summary in applied relative-abundance analyses \citep{yatsunenko2012human, micha2014global} despite being geometrically inconsistent with the simplex.

\noindent\textbf{Simulation I.} We generate data from $LN_p(\muv, \Iv_{p-1})$ under four mean structures that span common patterns of relative abundance: a smooth Gaussian decay $\mu_j \propto \exp(-j^2/p^2)$ (M1), a linear decay $\mu_j \propto p - j + 1$ (M2), a two-level block in which a few dominant components share a high abundance and the rest are uniformly low, with $\mu_j \propto 10$ for $j \leq 4$ and $\mu_j \propto 1$ otherwise (M3), and a power-law decay $\mu_j \propto j^{-2}$ in which abundance is concentrated in a small number of major components (M4). The four mean vectors are shown in the upper panels of Figure~2. M3 is included specifically as a stress test: with most of its mass on a fixed number of components, it violates Assumption~1 and probes how the estimator behaves outside the regime in which our asymptotic results apply.

\begin{figure}[!t]
  \centering
  \begin{subfigure}[b]{0.24\textwidth}
    \includegraphics[width=\textwidth]{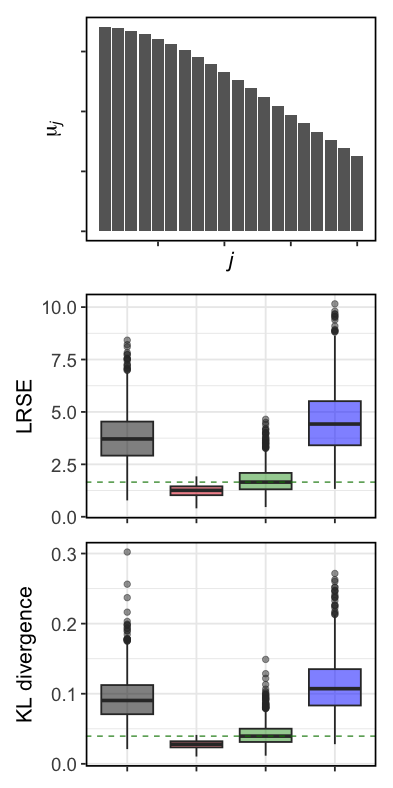}
    \caption{M1}
  \end{subfigure}
  \begin{subfigure}[b]{0.24\textwidth}
    \includegraphics[width=\textwidth]{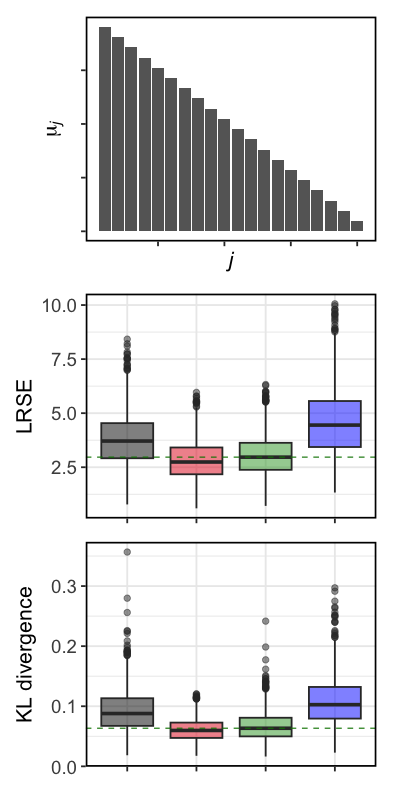}
        \caption{M2}
  \end{subfigure}
  \begin{subfigure}[b]{0.24\textwidth}
    \includegraphics[width=\textwidth]{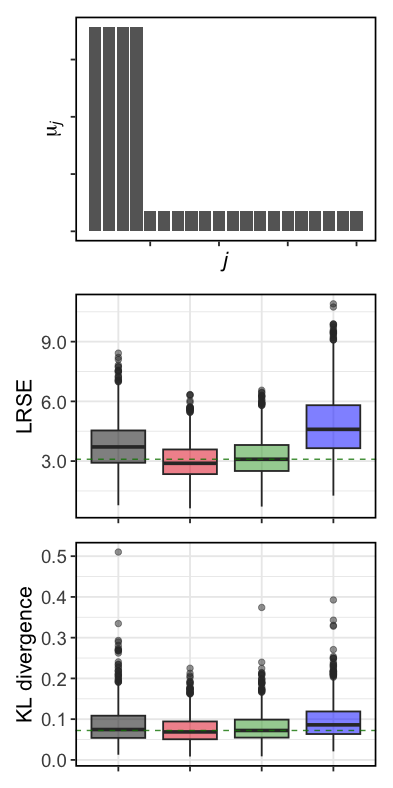}
        \caption{M3}
  \end{subfigure}
  \begin{subfigure}[b]{0.24\textwidth}
    \includegraphics[width=\textwidth]{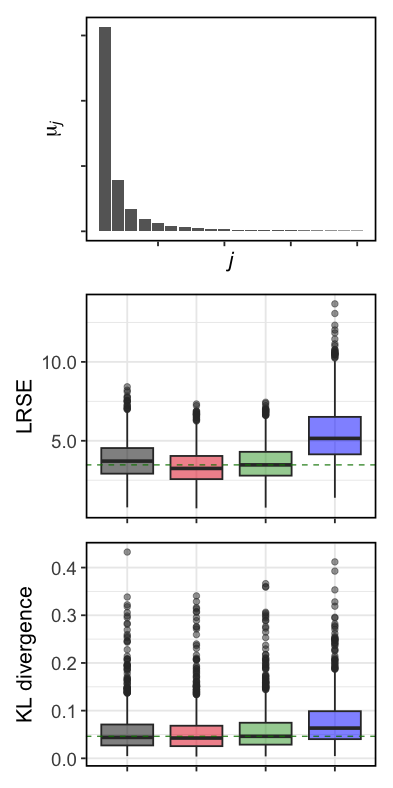}
        \caption{M4}
  \end{subfigure}
  \caption{Simulation I results for models M1--M4. Top: the true mean vectors $\muv$. Bottom: LRSE (upper row) and KL divergence (lower row) over 1{,}000 repetitions, comparing the closed geometric mean $\hat\muv_0$ (gray), the oracle shrinkage estimator $\hat\muv_{\mathrm{oracle}}$ (red), the proposed plug-in estimator $\propestm$ (green), and the arithmetic sample mean $\bar\xv$ (blue). The dashed line marks the median error of $\propestm$.}

\end{figure}

Figure~2 reports the results under the four mean decay patterns with $n = 5$ and $p = 20$. Both LRSE and KL divergence tell the same story: the shrinkage-based estimators outperform the closed geometric mean across all four mean structures, with the median error of $\propestm$ (dashed line) consistently lying below the geometric mean's error distribution. The proposed plug-in estimator tracks the oracle closely throughout, confirming that the plug-in factor $\hat\tau^*$ is a faithful surrogate for the unknown optimal $\tau^*$. The arithmetic sample mean shows the largest errors and the greatest variability under both metrics, reflecting its geometric mismatch with the simplex.

\begin{figure}[!t]
  \centering

  \begin{subfigure}[b]{0.24\textwidth}
    \includegraphics[width=\textwidth, trim=0 30pt 0 0]{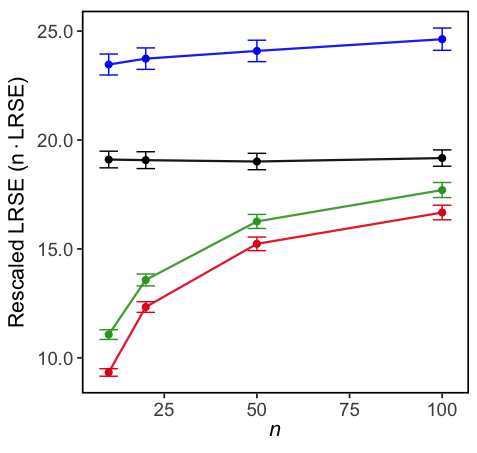}
    \caption{LRSE vs. $n$}
  \end{subfigure}
  \hfill %
  \begin{subfigure}[b]{0.24\textwidth}
    \includegraphics[width=\textwidth, trim=0 30pt 0 0]{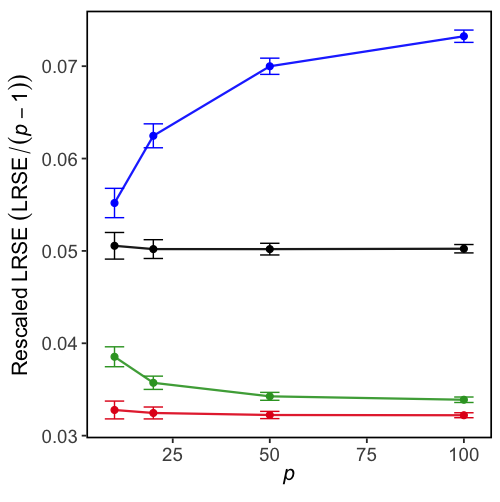}
    \caption{LRSE vs. $p$}
  \end{subfigure}
  \hfill
  \begin{subfigure}[b]{0.24\textwidth}
    \includegraphics[width=\textwidth, trim=0 30pt 0 0]{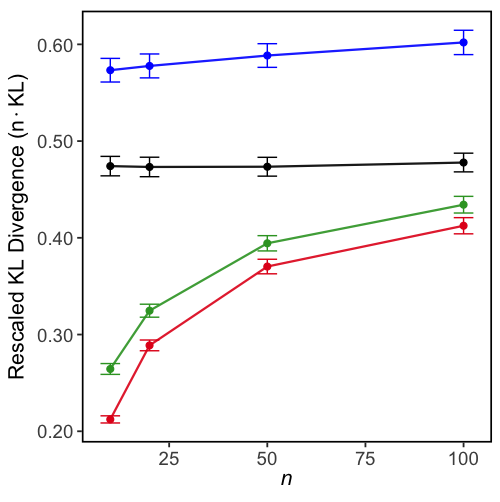}
    \caption{KL vs. $n$}
  \end{subfigure}
  \hfill
  \begin{subfigure}[b]{0.24\textwidth}
    \includegraphics[width=\textwidth, trim=0 30pt 0 0]{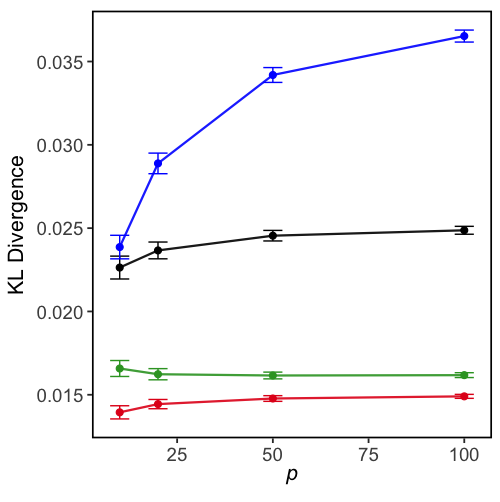}
    \caption{KL vs. $p$}
  \end{subfigure}
  \caption{Estimation error under Model M1 as a function of sample size and dimension. Panels (a) and (c) vary $n$ with $p = 20$ fixed; panels (b) and (d) vary $p$ with $n = 20$ fixed. Errors are reported on a rescaled axis for comparability across settings; bars span $\pm 2$ standard errors over 1{,}000 repetitions. Estimators and color coding as in Figure~2.}

\end{figure}

\begin{figure}[!t]
  \centering
  \begin{subfigure}[b]{0.24\textwidth}
    \includegraphics[width=\textwidth]{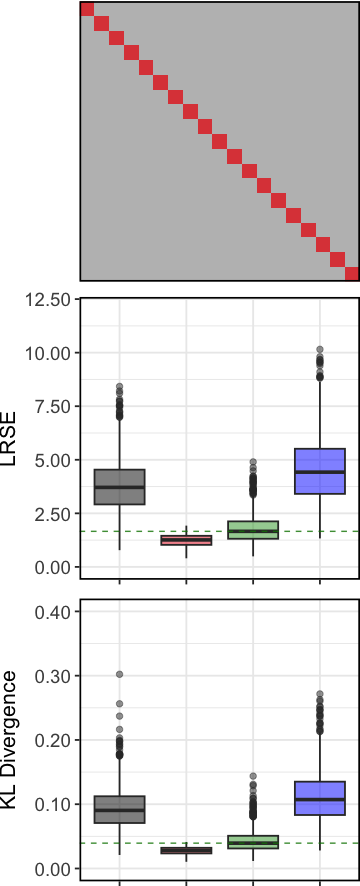}
    \caption{S1}
  \end{subfigure}
  \begin{subfigure}[b]{0.24\textwidth}
    \includegraphics[width=\textwidth]{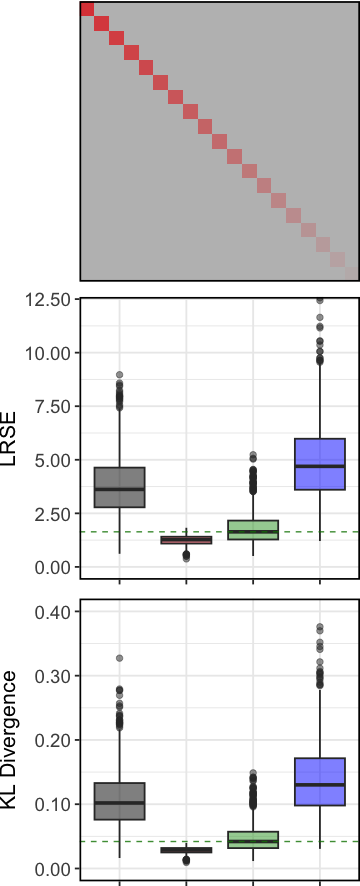}
        \caption{S2}
  \end{subfigure}
  \begin{subfigure}[b]{0.24\textwidth}
    \includegraphics[width=\textwidth]{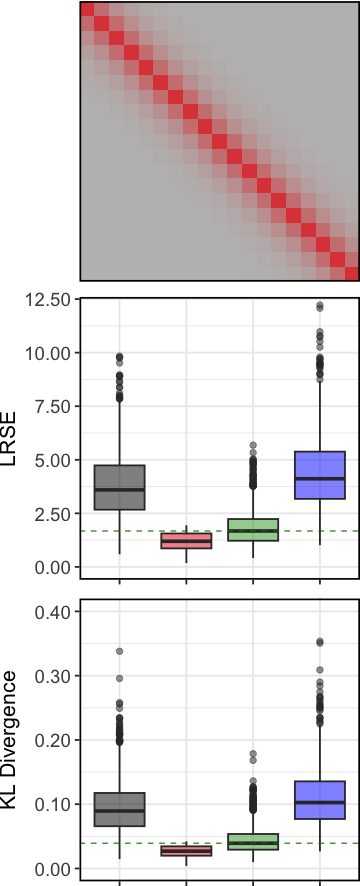}
        \caption{S3}
  \end{subfigure}
  \begin{subfigure}[b]{0.24\textwidth}
    \includegraphics[width=\textwidth]{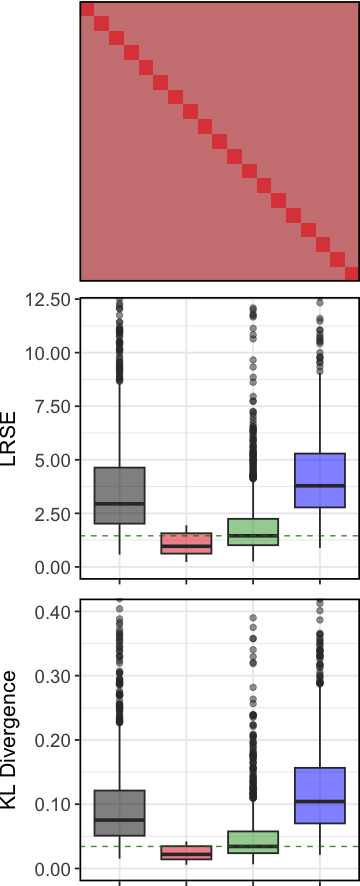}
        \caption{S4}
  \end{subfigure}
    \caption{Simulation II results for covariance structures S1--S4. Top: the ilr covariance matrix $\Sigmav$. Middle and bottom: LRSE and KL divergence over 1{,}000 repetitions. Estimators and color coding as in Figure~2.}

\end{figure}

Figure~3 reports performance under Model M1 as $n$ and $p$ are varied separately. The shrinkage estimators outperform the closed geometric mean and the arithmetic sample mean across the range of $(n, p)$ considered, with the plug-in estimator tracking the oracle especially closely in the high-dimensional regime. As expected, the relative advantage of shrinkage diminishes as $n$ grows: the plug-in, oracle, and closed geometric mean converge to a common error level. The arithmetic mean, by contrast, does not converge to this common level even for large $n$, since it converges to the Euclidean mean of the samples---an object that lies off the simplex's natural geometry and retains a structural bias regardless of sample size.

\noindent\textbf{Simulation II.} Fixing $\muv = $ M1, $n = 5$, and $p = 20$, we vary the ilr covariance $\Sigmav$ across four structures to assess the estimator's robustness to dependence structure: a spherical covariance $\Sigmav = \Iv_{p-1}$ (S1), a diagonal heteroskedastic covariance $\Sigmav = 2 p^{-1}\,\mathrm{diag}(p-1, p-2, \ldots, 1)$ (S2), an autoregressive covariance $\Sigmav_{ij} = \rho^{|i-j|}$ with $\rho = 0.5$ (S3), and a compound-symmetric covariance $\Sigmav = (1 - r)\Iv_{p-1} + r \mathbf{1}\mathbf{1}^\top$ with $r = 0.5$ (S4). The four covariance matrices are illustrated in the top row of Figure~4.

Figure~4 shows that the proposed estimator is robust to the covariance structure. The shrinkage estimators achieve lower LRSE and KL divergence than both the closed geometric mean and the arithmetic sample mean across all four covariance regimes. The dispersion of the errors increases with the correlation strength, most notably in the autoregressive and compound-symmetric cases, but the average risk reduction relative to the closed geometric mean remains stable. The plug-in estimator continues to track the oracle closely, indicating that $\hat\tau^*$ remains an effective surrogate for $\tau^*$ even under substantial cross-component dependence.

\subsection{Applications to Real Data}

We evaluate the proposed estimator on three datasets spanning the typical compositional applications motivating this work: microbial communities, dietary interventions, and household expenditure. The \texttt{Cow} microbiome dataset comprises phylum-level taxa from the rumen, cecum, and feces of 20 cows \citep{lourenco2020comparison}. Sparse taxa (more than 50\% zero entries) are merged into a single aggregate category, and the remaining zeros are imputed by half-minimum replacement. The \texttt{Diet-swap} dataset \citep{okeefe2015fat} contains microbiome profiles from a dietary intervention study contrasting Western (American) and traditional (African) diets, both before and after the diets were exchanged. We analyze the data at the family level, retaining the $p = 18$ taxa with nonzero abundance in at least $10\%$ of samples. The \texttt{EU Expenditure} dataset, available in the R package \texttt{robCompositions} \citep{templ2011robcompositions}, reports average household spending across 12 consumption categories for 27 EU member states.

\begin{table}[!t] %
\small
\centering
\setlength{\tabcolsep}{3pt} %
\caption{Performance comparison on real-world compositional datasets. The table reports the average LRSE and KL divergence with standard error computed over 1,000 subsampling repetitions, where $n$ denotes the subsample size. Standard errors are reported in parentheses.}

\resizebox{\textwidth}{!}{%
\begin{tabular}{ccccc cccc}
\toprule
\multirow{2}{*}{Dataset} & \multirow{2}{*}{Group} & \multirow{2}{*}{$N$} & \multirow{2}{*}{$p$} & \multirow{2}{*}{$n$} & \multicolumn{2}{c}{LRSE} & \multicolumn{2}{c}{KL Divergence} \\
\cmidrule(lr){6-7} \cmidrule(lr){8-9}
& & & & & $\hat\muv_0$ & $\propestm$ & $\hat\muv_0$ & $\propestm$ \\
\midrule
\texttt{Cow} & Rumen & 20 & 13 & 5 & 3.6030 (0.0811) & 3.4856 (0.0765) & 0.0095 (0.0002) & 0.0099 (0.0002) \\
    & Cecum & 20 & 10 & 5 & 4.3825 (0.1103) & 4.2883 (0.1056) & 0.0266 (0.0008) & 0.0270 (0.0008) \\
    & Feces & 20 & 10 & 5 & 4.2579 (0.0889) & 4.1850 (0.0868) & 0.0214 (0.0006) & 0.0219 (0.0006) \\
\cmidrule(lr){1-9}
\texttt{Diet-swap} & African & 50 & 18 & 5 & 1.9293 (0.0333) & 1.9286 (0.0341) & 0.0576 (0.0021) & 0.0574 (0.0021) \\
         &    (before swap)             &    &    & 10 & 1.0964 (0.0187) & 1.0959 (0.0188) & 0.0348 (0.0014) & 0.0347 (0.0014) \\
         & African  & 49 & 18 & 5 & 2.0647 (0.0349) & 2.0420 (0.0347) & 0.0580 (0.0020) & 0.0569 (0.0020) \\
         &   (after swap)      &    &    & 10 & 1.1956 (0.0202) & 1.1896 (0.0201) & 0.0328 (0.0012) & 0.0325 (0.0012) \\
         & American & 62 & 18 & 5 & 1.8572 (0.0294) & 1.8416 (0.0294) & 0.0350 (0.0011) & 0.0347 (0.0011) \\
         &  (before swap)     &    &    & 10 & 1.0300 (0.0146) & 1.0267 (0.0146) & 0.0187 (0.0006) & 0.0186 (0.0006) \\
         & American  & 61 & 18 & 5 & 1.8475 (0.0309) & 1.8255 (0.0302) & 0.0376 (0.0013) & 0.0374 (0.0013) \\
         &  (after swap)     &    &    & 10 & 1.0072 (0.0163) & 1.0013 (0.0162) & 0.0212 (0.0007) & 0.0211 (0.0007) \\
\midrule
\texttt{EU Expenditure} &  & 27 & 12 & 5 & 0.4793 (0.0102) & 0.4653 (0.0096) & 0.0146 (0.0003) & 0.0142 (0.0003) \\
           &    &    &    & 10 & 0.3188 (0.0065) & 0.3151 (0.0064) & 0.0096 (0.0002) & 0.0095 (0.0002) \\
\bottomrule
\end{tabular}
}
\end{table}

We evaluate estimation performance using the subsampling validation framework of \citet{efron1973stein}. For each dataset, we draw a subsample of size $n$, compute the estimator, and record its LRSE and KL divergence from the closed geometric mean of the remaining $N - n$ samples, which serves as a proxy for the population mean. The procedure is repeated $1{,}000$ times.

Table~1 reports the resulting average LRSE and KL divergence with standard errors. The proposed plug-in estimator $\propestm$ achieves lower LRSE than the closed geometric mean $\hat\muv_0$ across all settings. The KL divergences are also lower for $\propestm$ in the \texttt{Diet-swap} and \texttt{EU Expenditure} datasets, while in the \texttt{Cow} microbiome dataset $\hat\muv_0$ achieves marginally lower KL across all three body sites. This pattern is consistent with the construction of $\hat\tau^*$: the plug-in factor is derived to minimize the LRSE risk in the log-ratio space rather than the KL divergence, so small KL discrepancies in either direction are possible even when LRSE strictly improves. Taken together, the results confirm that the proposed estimator provides a robust improvement over the geometric mean on real compositional data.

\section{Conclusion}

We have shown that Stein's phenomenon extends in a strong form to the unit simplex: the closed geometric mean is inadmissible in $p \geq 5$ dimensions, and a simple powering-based shrinkage toward the barycenter strictly improves on it under log-ratio squared-error loss. The proposed estimator arises from a penalized Kullback--Leibler objective, admits a closed-form plug-in, and is computationally trivial — no cross-validation, no iterative optimization. Theoretical analysis shows that the probability that shrinkage is beneficial tends to one as the dimension grows, and simulations and applications to microbiome and household-expenditure data confirm consistent risk reduction in finite samples.

The barycenter is the natural shrinkage target in the absence of prior information, but the same construction applies to any fixed interior composition, so substantive prior knowledge can be encoded through an alternative target without modifying the theory. More broadly, the results suggest that shrinkage on the simplex should be a default tool wherever compositional means are estimated in moderate or high dimensions, much as James--Stein shrinkage is for unconstrained means. Natural directions for future work include analogous shrinkage estimators for compositional covariance matrices and regression coefficients.

\section*{Funding}
This work was supported by National IT Industry Promotion Agency (NIPA) grant funded by the Korea government (MSIT) (AI-Based Dark Factory Design-Deployment Solution Development, No. RS-2026-25621604), and National Research Foundation of Korea (NRF) grants (RS-2026-25597323, RS-2026-25517529).

\section*{Disclosure statement}
The authors report there are no competing interests to declare.

\clearpage
\spacingset{1.3}

\clearpage
\spacingset{1.35}
\phantomsection
\pdfbookmark[0]{Supplementary Material}{supplement}
\begin{center}
  {\Large\bfseries Supplementary Material}
\end{center}

The supplementary material contains extensions to general covariance structures, investigations into the robustness of zero-replacement strategies, and detailed mathematical proofs of the main results.

\setcounter{section}{0}
\setcounter{equation}{0}
\setcounter{figure}{0}
\setcounter{table}{0}
\setcounter{assumption}{0}
\renewcommand{\thesection}{S\arabic{section}}
\renewcommand{\theequation}{S\arabic{equation}}
\renewcommand{\thefigure}{S\arabic{figure}}
\renewcommand{\thetable}{S\arabic{table}}
\renewcommand{\theassumption}{S\arabic{assumption}}
\renewcommand{\theHsection}{supp.\arabic{section}}
\renewcommand{\theHequation}{supp.\arabic{equation}}
\renewcommand{\theHfigure}{supp.\arabic{figure}}
\renewcommand{\theHtable}{supp.\arabic{table}}
\providecommand{\theHassumption}{}
\renewcommand{\theHassumption}{supp.\arabic{assumption}}

\section{Case with general covariance \texorpdfstring{$\Sigmav$}{Sigma}}

In this section, we extend our analysis to a general symmetric positive-definite covariance matrix $\Sigmav$. Let $\Sigmav = \Vv \Vv^\top$ denote its Cholesky decomposition, where $\Vv$ is nonsingular. We investigate the properties of the optimal shrinkage factor $T$, specifically its probability distribution and moments, under this generalized setting.

If the data follow a logistic-normal distribution $LN_p(\muv, \Sigmav)$, the cumulative distribution function (CDF) of $T$ is given by:
\[
F(t) = \Phi\left( -\frac{\sqrt{n}\left\| \ilr (\muv) \right\|^2}{\sqrt{\ilr (\muv)^\top \Sigmav \ilr (\muv)}} \right) + \Pr\left(\left\Vert \Vv\Uv \right\Vert^2 \le \frac{(n+t)^2}{4n}\left\Vert\ilr(\muv)\right\Vert^2\right)\operatorname{sgn}(n+t),
\]
where $\Uv$ follows a multivariate normal distribution $\Uv \sim N_{p-1}(\mv, \Iv)$ with mean vector $\mv = 0.5({n-t})/\sqrt{n}~\Vv^{-1}\ilr(\muv)$.

\begin{figure}[ht]
    \centering
    \includegraphics[width=0.75\linewidth]{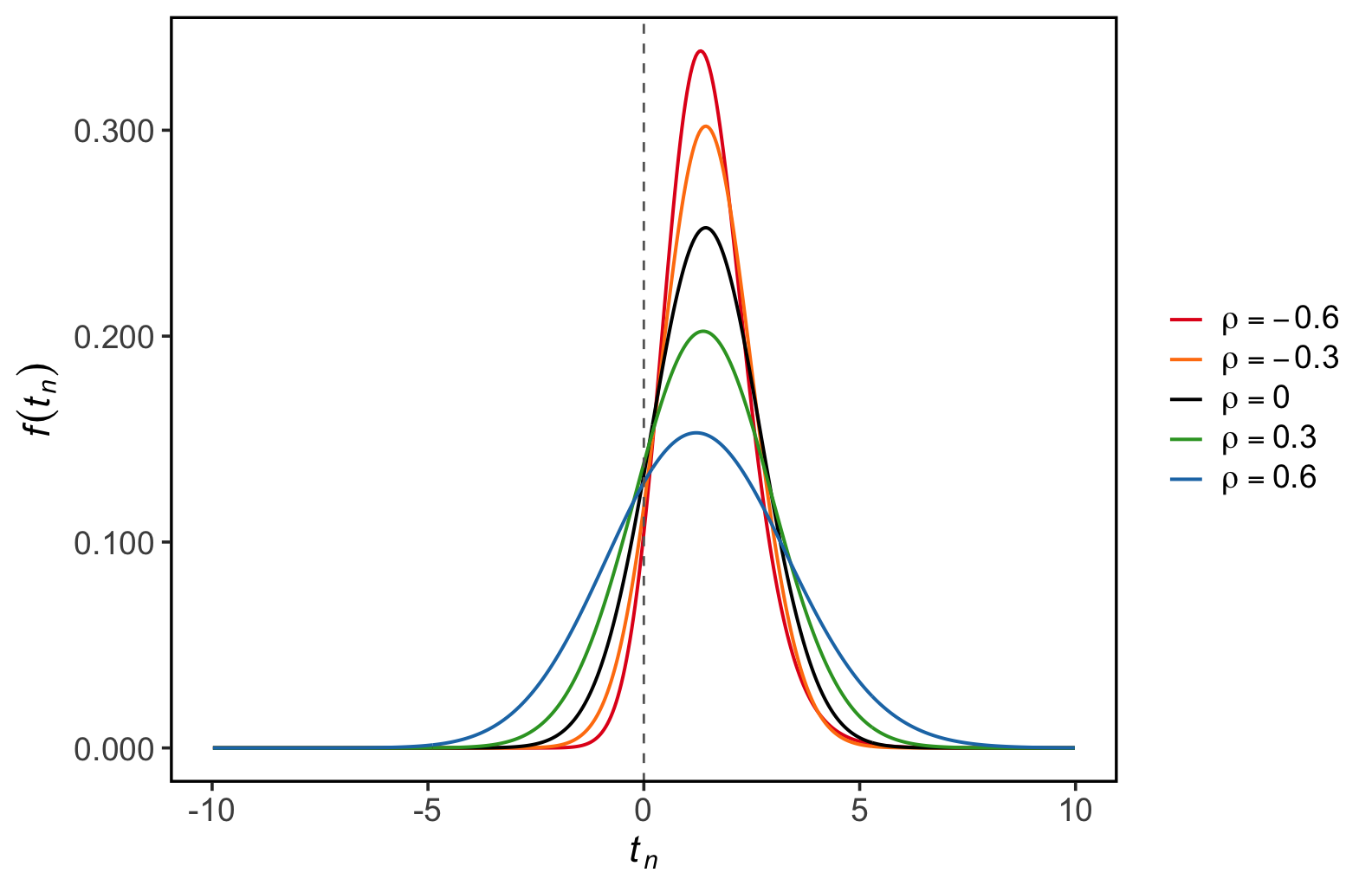}
    \caption{The density of $T$ under $LN_p(\muv, \Sigmav)$ where the mean vector is $\muv = \Cc[(1, 2, \ldots, p)]$ with $(n,p)=(20,20)$, and the covariance matrix is $\Sigmav_{ij} = \rho^{|i-j|}$ for $\rho \in \{-0.6, -0.3, 0, 0.3, 0.6\}$.}

\end{figure}

Figure S1 illustrates the distribution of $T$ under an autoregressive covariance structure, where $\Sigmav_{ij} = \rho^{| i-j|}$ for varying $\rho$. We observe that the probability of positive shrinkage, $\Pr(T>0)$, increases when $\rho < 0$. This indicates that shrinkage estimation is particularly beneficial when components are negatively correlated. This finding is consistent with the spherical case discussed previously, where a higher variance $\sigma^2$—which intuitively corresponds to stronger total variability and negative correlation constraints in the simplex—resulted in a larger optimal shrinkage factor.

To establish asymptotic expressions for the mean and variance of $T$, we impose a regularity condition on the spectrum of the covariance matrix $\Sigmav$.

\begin{assumption} All eigenvalues of $\Sigmav$ lie within a bounded interval $[c_\text{min},~c_\text{max}]$, where $0 < c_\text{min} \le c_\text{max} < \infty$ are fixed constants.
\end{assumption}

Under Assumption S1, the expected value of $T$ admits the following expansion:
\[
\E[T] = \frac{\tr(\Sigmav)}{\Vert\ilr(\muv)\Vert^2} + O\left(p^{-1}\right).
\]
Furthermore, the variance satisfies:
\begin{align*}
\var[T] &= \frac{2\tr(\Sigmav^2)}{ \Vert\ilr(\muv)\Vert^4} + \frac{n \cdot \ilr(\muv)^\top\Sigmav\ilr(\muv)}{\Vert\ilr(\muv)\Vert^4} - \frac{2\tr(\Sigmav)\ilr(\muv)^\top\Sigmav\ilr(\muv)}{\Vert\ilr(\muv)\Vert^6} \\
&\quad + \frac{\tr(\Sigmav)^2\ilr(\muv)^\top\Sigmav\ilr(\muv)}{n \Vert\ilr(\muv)\Vert^8} + O(p^{-2}) \\
&= O(p^{-1}).
\end{align*}
Motivated by the leading order term of $\E[T]$, we define the natural plug-in estimator $\hat{\tau}^*$ by substituting the population parameters with their sample counterparts:
\[
\hat{\tau}^* := \frac{\tr(\hat\Sigmav)}{\|\ilr(\hat\muv_0)\|^2}.
\]
Notably, this estimator generalizes the result from the previous section; it reduces exactly to the spherical estimator when $\Sigmav = \sigma^2 \Iv$.

\section{Effect of Zero Replacement}

\begin{figure}
  \centering
  \begin{subfigure}[t]{0.47\textwidth}
    \raggedright
    \textbf{(a)}\\
    \includegraphics[width=\textwidth]{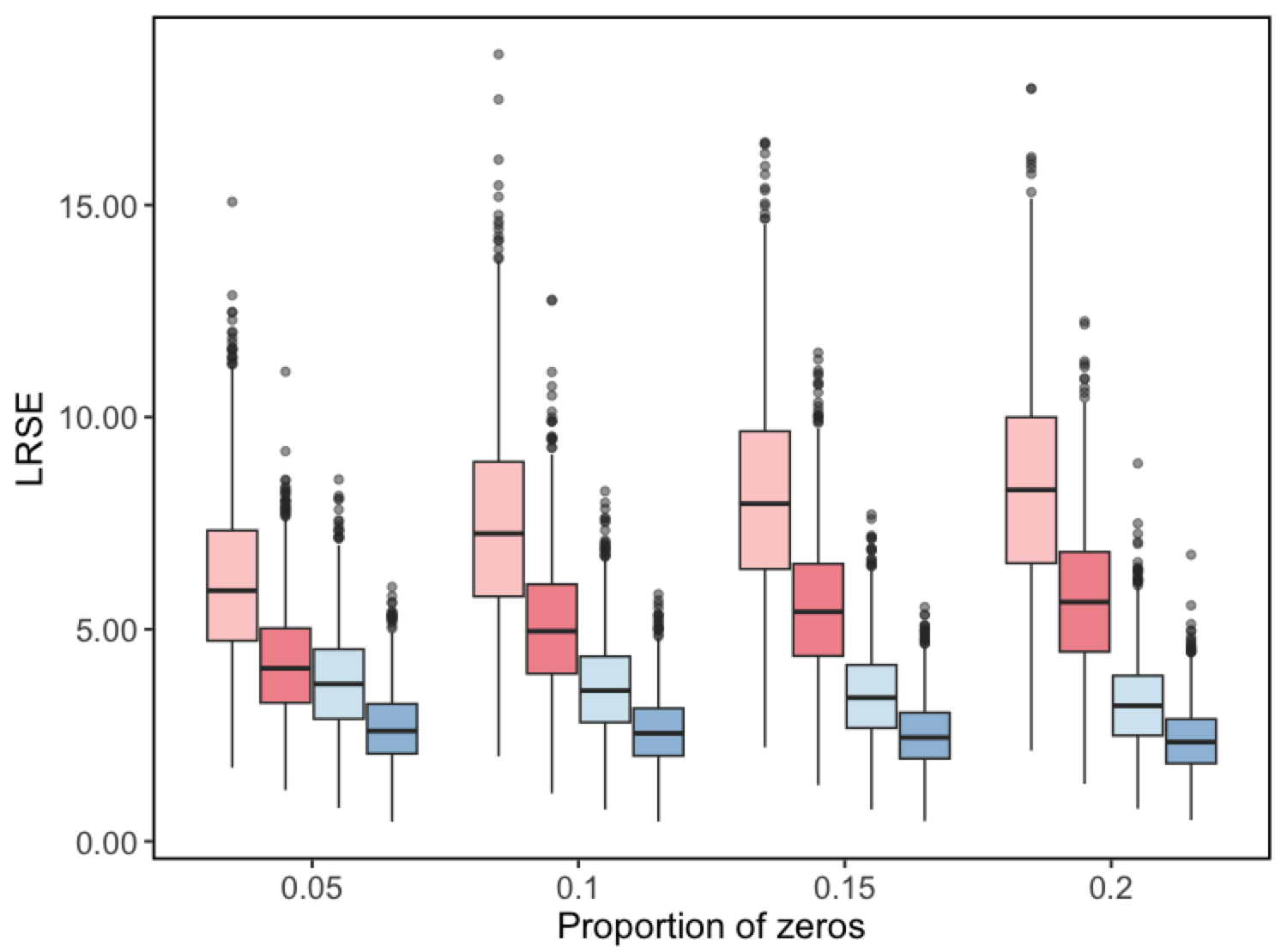}
  \end{subfigure}
  \hfill
  \begin{subfigure}[t]{0.47\textwidth}
    \raggedright
    \textbf{(b)}\\
    \includegraphics[width=\textwidth]{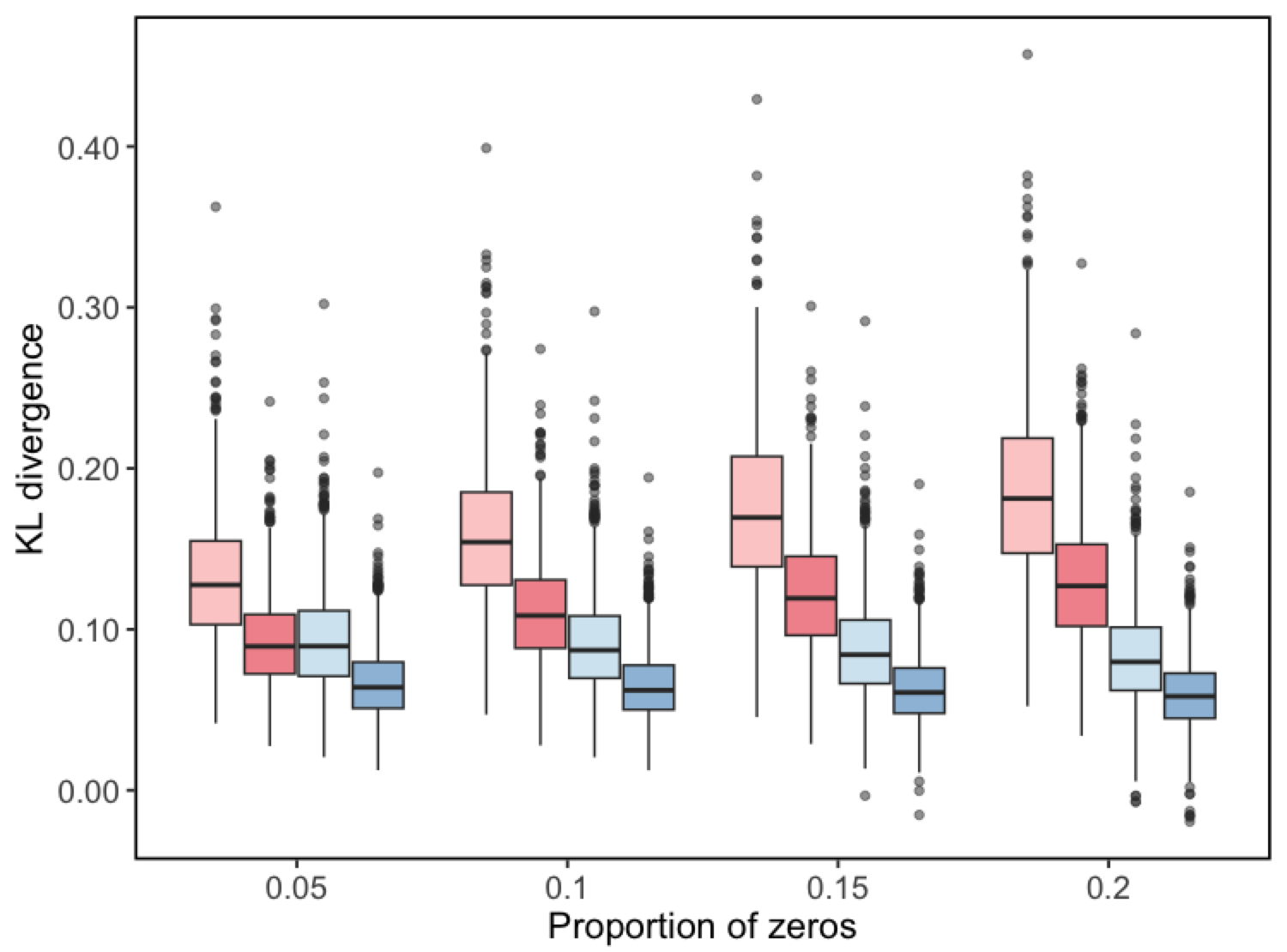}
  \end{subfigure}

  \vspace{0.25cm}
  \includegraphics[width=0.6\textwidth]{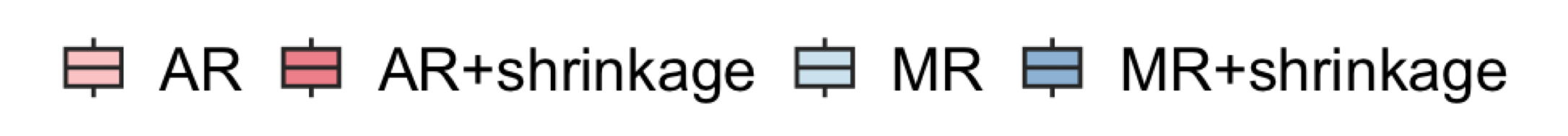}

    \caption{Performance of $\hat\muv_0$ and the shrinkage estimator for datasets with rounded zeros, as evaluated by (a) LRSE and (b) KL divergence. Zero values are handled using both additive and multiplicative replacement strategies. Each dataset contains $n=5$ samples from $LN_{p}(\boldsymbol{\mu}, \mathbf{I}_{p-1})$, where $\boldsymbol{\mu}$ follows Gaussian-decay mean model. The proportion of rounded zeros ranges from $0.05$ to $0.20$ in increments of $0.05$.}

\end{figure}

In this section, we empirically investigate the effect of zero replacement on the proposed shrinkage estimator when the data contain rounded zeros. We assume any component below a measurement threshold is recorded as zero and consider two methods for mapping these observations into the interior of the simplex:
\begin{itemize}
\item \textbf{Method 1: Additive Replacement Strategy} \citep{aitchison1986statistical}. This method replaces a composition $\xv \in \Delta^{p-1}$ with a strictly positive vector $\tilde{\xv}$ by adding a small mass to zero components and adjusting non-zeros subtractively:
\[\tilde{x}_j =
\begin{cases}
\frac{\delta(p_0+1)(p-p_0)}{p^2}, & \text{if } x_j = 0, \\
x_j-\frac{\delta(p_0+1)p_0}{p^2}, & \text{if } x_j > 0,
\end{cases}
\]

where $p_0 = \sum_{j=1}^p 1_{\{j:x_j=0\}}$ denotes the number of zero components. As the additive method does not prescribe a specific $\delta$, we adopt $\delta = 0.5 \cdot \min(\xv_{\{x_j > 0\}})$ as a robust default.

\item \textbf{Method 2: Multiplicative Replacement Strategy} \citep{martin2003dealing}. This approach imputes zeros with a small value $\delta$ and rescales the non-zero components multiplicatively, thereby preserving the ratios between non-zero parts:
\[
\tilde{x}_j =
\begin{cases}
\delta, & \text{if } x_j = 0, \\
(1 - p_0\delta)x_j, & \text{if } x_j > 0.
\end{cases}
\]
For this method, we follow the recommendation of \citet{palarea2015zcompositions} and set $\delta = 0.65 \cdot \min(\xv_{\{x_j > 0\}})$, a choice shown to minimize distortion in the covariance structure.
\end{itemize}

Figure S2 presents the experimental results for each zero replacement method, with $(n,p)=(5,20)$ and the proportion of rounded zeros ranging from $0.05$ to $0.2$. The data consist of $n$ samples simulated from $\mathbf{X}\sim LN_p(\muv, \sigma^2\Iv_{p-1})$, where $\sigma^2 = 1$ and $\muv$ follows the Gaussian-decay model (M1). The results demonstrate that the shrinkage estimator performs better regardless of the preprocessing technique used. This indicates that the advantage of the proposed method is practically invariant to the choice of zero-replacement, this robustness persists across varying levels of sparsity, confirming the estimator's effectiveness even when zeros are present.

\section{Proof of Results}

\subsection{Proof of Theorem~1}
The objective function in (1) can be expressed as
$$Q(\muv) = (n+\tau) \sum_{j=1}^p \mu_j\log\mu_j -\sum_{j=1}^p \mu_j c_j,$$
where $c_j = \sum_{i=1}^n \log{x_{ij}} + \tau \log \nu_j$.
To enforce the unit-sum constraint, we introduce the Lagrangian
$$L(\muv, \lambda) = Q(\muv) + \lambda \bigg(\sum_{j=1}^p \mu_j -1\bigg).$$
Since $Q(\muv)$ is strictly convex, the unique minimizer satisfies the first-order condition:
\begin{align*}
\frac{\partial L}{\partial \mu_k}(\muv^*, \lambda) = (n+\tau) (\log \mu_k^* +1) - c_k + \lambda = 0.
\end{align*}
Solving for $\mu_k^*$ yields
\begin{align*}
\mu_k^* = \exp \bigg(\frac{c_k - \lambda}{n+\tau} - 1\bigg) \propto \exp\bigg(\frac{c_k}{n+\tau}\bigg).
\end{align*}
Finally, imposing the constraint $\sum_{k=1}^p \mu_k^* = 1$ provides the normalization constant. Since the barycenter $\nu_j = 1/p$ is constant for all $j$, we have the closed-form solution:
\begin{align*}
\mu_k^* = \frac{\exp\big(\frac{c_k}{n+\tau}\big)}{\sum_{j=1}^p \exp\big(\frac{c_j}{n+\tau}\big)}
= \frac{\Big(\prod_{i=1}^n x_{ik}^{1/n}\Big)^{\frac{n}{n+\tau}}} {\sum_{j=1}^p \Big(\prod_{i=1}^n x_{ij}^{1/n}\Big)^{\frac{n}{n+\tau}}}.
\end{align*}

\subsection{Proof of Theorem 2}
We derive the closed-form expression for the optimal shrinkage factor $T$ that minimizes LRSE. From the definition of the shrinkage estimator in (2),
$$
\ilr(\hmus_S) = \frac{n}{n + \tau}  \ilr(\hat\muv_0).
$$
Substituting into the LRSE expression,
$$
\text{LRSE}(\hmus_S) = \left\| \ilr(\muv) - \frac{n}{n + \tau} \ilr(\hat\muv_0) \right\|^2.
$$
Taking the derivative of the LRSE with respect to $\tau$ yields
\begin{align*}
    \frac{\partial}{\partial \tau}\text{LRSE}(\hmus_S) = \frac{2n}{(n + \tau)^2} \left( \left\langle \ilr(\muv), \ilr(\hat\muv_0) \right\rangle
    - \frac{n}{n + \tau}
    \left\| \ilr(\hat\muv_0) \right\|^2 \right).
\end{align*}
Setting this derivative to zero at $\tau = T$ and solving for $T$ yields the closed-form solution in Theorem~2.

\subsection{Proof of Theorem 3}

Define $\yv_i = \ilr(\xv_i)$ and $\thetav = \ilr(\muv)$. Under the assumption $\yv_i \sim N_{p-1}(\thetav, \sigma^2\Iv_{p-1})$, the transformed sample geometric mean $\bar{\yv} := \ilr(\hat\muv_0)$ satisfies
\[\bar{\yv} \sim N_{p-1}\!\left(\thetav, \frac{\sigma^2}{n}\Iv_{p-1}\right).\]
It follows that $\langle \thetav, \bar{\yv} \rangle \sim N\big(\|\thetav\|^2, {\sigma^2}n^{-1}\|\thetav\|^2\big)$, which immediately implies
\[
\Pr\big(\langle\thetav,\bar{\yv}\rangle < 0\big) = \Phi\left(-\frac{\|\thetav\|}{\sigma/\sqrt{n}}\right).
\]
Using the definition of $T$ in (4), the inequality $T \le t$ rearranges to:
$$\frac{\|\bar{\yv}\|^2}{\langle\thetav,\bar{\yv}\rangle} \le 1 + \frac{t}{n}.$$

Taking probabilities yields the decomposition:
\begin{align}
\Pr(T\le t)
&=\Pr\Big(\|\bar{\yv}\|^2 \le (1+t/n) \langle \thetav,\bar{\yv}\rangle,\ \langle \thetav,\bar{\yv}\rangle>0\Big) \notag\\
&\quad +\Pr\Big(\|\bar{\yv}\|^2 \ge (1+t/n) \langle \thetav,\bar{\yv}\rangle,\ \langle \thetav,\bar{\yv}\rangle<0\Big).
\end{align}

We evaluate (S1) based on the sign of $(1+t/n)$:

\begin{itemize}
\item $t > -n$:  When $\langle \thetav,\bar{\yv}\rangle < 0$, it is trivial that  $\|\bar{\yv}\|^2 \ge (1+t/n)\langle \thetav, \bar{\yv}\rangle$. Thus,
\begin{equation}
 \Pr(T\le t) = \Pr\Big(\|\bar{\yv}\|^2 \le (1+t/n) \langle \thetav,\bar{\yv}\rangle\Big) + \Pr\big(\langle \thetav,\bar{\yv}\rangle < 0\big).
\end{equation}

\item $t < -n$: When $\langle \thetav,\bar{\yv}\rangle \ge 0$, it is impossible that $\|\bar{\yv}\|^2 \le (1+t/n)\langle \thetav,\bar{\yv}\rangle$. Thus:
\begin{equation}
\Pr(T\le t) = \Pr\big(\langle \thetav,\bar{\yv}\rangle < 0\big) - \Pr\Big(\|\bar{\yv}\|^2 \le (1+t/n) \langle \thetav,\bar{\yv}\rangle\Big).
\end{equation}
\end{itemize}

To evaluate $\Pr(\|\bar{\yv}\|^2 \le (1+t/n) \langle \thetav,\bar{\yv}\rangle)$, we define the standardized variable $\zv = {\sqrt{n}} \bar{\yv}/\sigma \sim N_{p-1}(\mv, \Iv_{p-1})$ with $\mv = {\sqrt{n}} \thetav/\sigma$. Letting $a = (1+t/n)/2$, the event is equivalent to $\|\zv - a\mv\|^2 \le a^2\|\mv\|^2$. Recognizing $\|\zv - a\mv\|^2 \sim \chi^2_{p-1}(\lambda)$ with $\lambda = (1-a)^2\|\mv\|^2$, we derive the probability as:\begin{equation}
G_{p-1,\lambda}\left(\frac{(n+t)^2}{4\sigma^2 n} \|\thetav\|^2\right), \quad \text{where } \lambda = \frac{(n-t)^2}{4\sigma^2 n} \|\thetav\|^2.
\end{equation}
Merging this result with the probability decompositions in (S2)--(S3) yields the final CDF:
$$F(t;\muv,\sigma^2)
= \Phi\!\left(-\frac{\|\ilr(\muv)\|}{\sigma/\sqrt{n}}\right) + \operatorname{sgn}(n+t) G_{p-1,\lambda}\!\left(\frac{(n+t)^2}{4\sigma^2 n} \|\ilr(\muv)\|^2\right).$$

\subsection{Proof of Equation~(6)}

For convenience, define
$$x(t) := \frac{(n+t)^2}{4 \sigma^2n}\|\ilr (\muv)\|^2,\quad \lambda(t) := \frac{(n-t)^2}{4 \sigma^2n}\|\ilr (\muv)\|^2.$$
Since the Gaussian term in $F(t)$ is independent of $t$ and $\operatorname{sgn}(n+t)$ is locally constant for $t \neq -n$, the density is given by
$$f(t;\muv,\sigma^2)
=\operatorname{sgn}(n+t) \frac{d}{dt} G_{p-1,\lambda(t)}\!\big(x(t)\big).$$
Applying the chain rule yields:
\begin{equation}\frac{d}{dt} G_{p-1,\lambda(t)}\big(x(t)\big)=\frac{\partial G_{p-1,\lambda(t)}\big(x(t)\big)}{\partial x} x'(t)+\frac{\partial G_{p-1,\lambda(t)}\big(x(t)\big)}{\partial \lambda}\lambda'(t).
\end{equation}
The partial derivative with respect to $x$ is the density $g_{p-1,\lambda}(x)$. For the derivative with respect to $\lambda$, we invoke the identity:
$$\frac{\partial}{\partial \lambda} G_{p-1,\lambda}(x) = -\, g_{p+1,\lambda}(x).$$
Substituting the derivatives
$$x'(t)=\frac{n+t}{2\sigma^2 n}\|\ilr (\muv)\|^2, \quad \lambda'(t)=-\frac{n-t}{2\sigma^2 n}\|\ilr (\muv)\|^2$$
into (S5), we obtain:
$$\frac{d}{dt} G_{p-1,\lambda(t)}\!\big(x(t)\big)
=\frac{\|\ilr (\muv)\|^2}{2\sigma^2 n}\Big\{(n+t) g_{p-1,\lambda(t)}\!\big(x(t)\big)
+(n-t) g_{p+1,\lambda(t)}\!\big(x(t)\big)\Big\}.$$
Multiplying by $\operatorname{sgn}(n+t)$ yields the PDF for all $t\neq -n$. By continuity, the expression also holds at $t=-n$.

\subsection{Proof of Theorem 4}

Using the CDF from Theorem~3 at $t=0$, we obtain the probability of positive shrinkage:
$$\Pr(T>0) = 1 - \Phi\left(-\frac{\|\ilr(\muv)\|}{\sigma/\sqrt{n}}\right) - G_{p-1,\lambda}(\lambda),$$
with $\lambda = n (4 \sigma^2)^{-1} \|\ilr(\boldsymbol{\mu})\|^2$.
To bound the chi-square term, we invoke the strict monotonicity of the CDF $G_{k,\lambda}(x)$ with respect to the degrees of freedom $k$. That is, $G_{p-1,\lambda}(\lambda) \le G_{1,\lambda}(\lambda)$ for $p \ge 2$.
Using the representation $\chi^2_1(\lambda) \stackrel{d}{=} (Z+\sqrt{\lambda})^2$ where $Z \sim N(0,1)$, the term $G_{1,\lambda}(\lambda)$ simplifies to:
$$G_{1,\lambda}(\lambda)
= \Phi(\sqrt{\lambda}-\sqrt{\lambda}) - \Phi(-\sqrt{\lambda}-\sqrt{\lambda})
= \frac{1}{2} - \Phi\left(-\frac{\|\ilr(\muv)\|}{\sigma/\sqrt{n}}\right).$$
Substituting this bound into the main equation yields:
$$\Pr(T>0) \ge 1 - \Phi\left(-\frac{\|\ilr(\muv)\|}{\sigma/\sqrt{n}}\right) - \left[\frac{1}{2} - \Phi\left(-\frac{\|\ilr(\muv)\|}{\sigma/\sqrt{n}}\right)\right] = \frac{1}{2}.$$
This inequality is strict whenever $p \ge 3$, as the degrees of freedom $p-1 > 1$ ensure strict monotonicity of the noncentral chi-square CDF.

\subsection{Proof of Theorem 5}

From the definition,
\[
T
= n\!\left(\frac{\|\ilr(\hat\muv_0)\|^2}{\langle \ilr(\muv),\ilr(\hat\muv_0)\rangle}-1\right).
\]
Expanding the numerator and denominator around the true mean $\ilr(\muv)$ allows us to write $T = n(A/B)$, where
$$A = \Big\|\tfrac{\sigma}{\sqrt{n}}\zv\Big\|^2 + \Big\langle\ilr(\muv),\tfrac{\sigma}{\sqrt{n}}\zv\Big\rangle,
\qquad
B = \Big\langle\ilr(\muv),\tfrac{\sigma}{\sqrt{n}}\zv\Big\rangle + \|\ilr(\muv)\|^2,$$
and $$\zv = \frac{\ilr(\hat\muv_0)-\ilr(\muv)}{\sigma/\sqrt{n}} \sim N_{p-1}(\mathbf{0},\Iv_{p-1})$$.

Using the second-order Taylor expansions for the moments of a ratio $A/B$ about $(\E[A],\E[B])$ \citep{van2000mean}, we approximate $\E[T]$ and $\var[T]$. To facilitate the calculation of mixed moments, we decompose $\zv$ into a projection $U$ onto the direction of the mean and an orthogonal component $V$:
$$U := \frac{\langle\ilr(\muv),\zv\rangle}{\|\ilr(\muv)\|} \sim N(0,1),
\qquad
V := \|\zv\|^2 - U^2 \sim \chi^2_{p-2}.$$
Given the independence of $U$ and $V$, and using moments $\E[U^2]=1$, $\E[U^4]=3$, and $\E[V]=p-2$, we derive the necessary expectations:
\[
\E[A]=\frac{(p-1)\sigma^2}{n},\qquad
\var(A)=\frac{2(p-1)\sigma^4}{n^2}
        + \frac{\sigma^2\|\ilr(\muv)\|^2}{n},
\]
\[
\E[B]=\|\ilr(\muv)\|^2,\qquad
\var[B]=\frac{\sigma^2}{n}\|\ilr(\muv)\|^2,\qquad
\Cov[A,B]=\frac{\sigma^2}{n}\|\ilr(\muv)\|^2.
\]
Furthermore, defining $C = \sigma^2 n^{-1} (V+U^2-p+1)$, the centered variables become $A-E(A) = C + \sigma n^{-1/2} \|\text{ilr}(\boldsymbol{\mu})\| U$ and $B-E(B) = \sigma n^{-1/2} \|\text{ilr}(\boldsymbol{\mu})\| U$. It follows that:
\begin{align*}
\E[(A-\E[A])^2(B-\E[B])] &= 4\frac{\sigma^4}{n^2}\|\ilr(\muv)\|^2, \\
\E[(A-\E[A])(B-\E[B])^2] &= 2\frac{\sigma^4}{n^2}\|\ilr(\muv)\|^2, \quad \E[(B-\E[B])^3] = 0.
\end{align*}
Substituting these into the Taylor expansions yields the asymptotic moments:
\begin{align*}
\E[T] &\approx \frac{(p-2)\sigma^2}{\|\ilr(\muv)\|^2} + \frac{(p+1)\sigma^4}{n \|\ilr(\muv)\|^4}, \\
\var[T] &\approx \frac{n\sigma^2}{\|\ilr(\muv)|^2} + \frac{(p-1)^2\sigma^6}{n \|\ilr(\muv)\|^6} - \frac{8\sigma^4}{\|\ilr(\muv)\|^4} + \frac{8(p-1)\sigma^6}{n \|\ilr(\muv)\|^6}.
\end{align*}
Under Assumption~1, where $\|\ilr(\muv)\|^2$ scales linearly with $p$, $\E[T]$ is dominated by the first term, and $\var[T]$ decays as $O(p^{-1})$ for fixed $n$.

\subsection{Proof of Theorem 6}

We invoke Cantelli's inequality (also known as the one-sided Chebyshev inequality) to lower-bound the probability of positive shrinkage:
\begin{align}
\Pr(T > 0) \ge 1 - \frac{\var[T]}{\var[T] + \E[T]^2}.
\end{align}
Under Assumption 1, we have $\|\ilr(\muv)\|^2 = cp + O(1)$ for some constant $c > 0$. Then we expand the squared expectation and variance derived previously:
\begin{align*}
\E[T]^2 &= \left[\frac{(p-1)\sigma^2}{\|\ilr(\muv)\|^2} + O(p^{-1})\right]^2
= \left[\frac{\sigma^2}{c} + O(p^{-1})\right]^2
= \frac{\sigma^4}{c^2} + O(p^{-1}), \\
\var[T] &= \frac{n\sigma^2}{\|\ilr(\muv)\|^2} + \frac{(p-1)^2\sigma^6}{n\|\ilr(\muv)\|^6} + O(p^{-2}) \\
&= \frac{n\sigma^2}{cp} + \frac{\sigma^6}{c^3np} + O(p^{-2}).
\end{align*}
Substituting these asymptotic expressions into (S6), the lower bound becomes:
\begin{align*}
1 - \frac{\var[T]}{\var[T] + \E[T]^2}
&= 1 - \frac{\frac{1}{p}\left(\frac{n\sigma^2}{c} + \frac{\sigma^6}{c^3 n}\right) + O(p^{-2})}{\frac{\sigma^4}{c^2} + O(p^{-1})} \\
&= 1 - \frac{1}{p} \left( \frac{\frac{n\sigma^2}{c} + \frac{\sigma^6}{c^3 n}}{\frac{\sigma^4}{c^2}} \right) + O(p^{-2}) \\
&= 1 - \frac{1}{p} \left( \frac{cn}{\sigma^2} + \frac{\sigma^2}{cn} \right) + O(p^{-2}).
\end{align*}
Thus, as $p \to \infty$, the probability $\Pr(T>0)$ approaches 1 at a rate of $O(p^{-1})$.

\subsection{Proof of Theorem 7}

In ilr coordinates, the proposed estimator $\hat\muv^*_S$ corresponds to a shrinkage estimator of the form $(1 - \phi(w)/w)\bar{\yv}$, where the shrinkage function $\phi(w) = (w/n)(w+1/n)^{-1}$ and $w = n\|\bar\yv\|^2/\sum_{i=1}^n\|\yv_i-\bar\yv\|^2$ According to \citet{baranchik1970family}, this estimator is minimax and dominates the sample mean provided that $\phi(\cdot)$ is non-decreasing and bounded by $c_{n,p} = 2(p-3) / \{(n-1)(p-1)+2\}$.

First, $\phi'(w) = (nw+1)^{-2} > 0$, confirming monotonicity. Second, the global maximum of the shrinkage function is $\sup \phi(w) = 1/n$. A direct algebraic comparison shows that $1/n \le c_{n,p}$ holds whenever $p \ge 5$ and $n \ge 1$.
Since LRSE is exactly the squared error in ilr coordinates, these conditions imply that $\hat{\muv}_S$ dominates the geometric mean $\hat{\muv}_0$ on the simplex for any dimension $p \ge 5$.

\end{document}